\documentclass[journal]{IEEEtran}

\usepackage[T1]{fontenc}
\usepackage[utf8]{inputenc}
\usepackage[nocompress]{cite}
\usepackage{graphicx}
\usepackage{booktabs}
\usepackage{tabularx}
\usepackage{array}
\usepackage{xurl}
\usepackage{xcolor}
\usepackage[hidelinks]{hyperref}

\usepackage{etoolbox}
\patchcmd{\abstract}{---}{: }{}{\typeout{PATCHFAIL abstract}}
\patchcmd{\IEEEkeywords}{---}{: }{}{\typeout{PATCHFAIL keywords}}
\graphicspath{{figures/}}
\newcolumntype{L}[1]{>{\raggedright\arraybackslash}p{#1}}
\newcolumntype{Y}{>{\raggedright\arraybackslash}X}

\newcommand{\ev}[1]{event~#1~\cite{ev#1}}

\begin{document}

\title{Cyber Security in the Age of Attack Agents: A Timeline and Analysis of Agentic Offensive Frameworks, 2024 to 2026}

\author{Xavier~Bellekens%
\thanks{X. Bellekens is with Lupovis, United Kingdom (e-mail: xavier@lupovis.io).}%
\thanks{The dataset behind every table and figure is described in Section~\ref{sec:data}.}}

\markboth{}{Bellekens: Cyber Security in the Age of Attack Agents}

\bstctlcite{IEEEexample:BSTcontrol}
\maketitle

\begin{abstract}
The emergence of agentic offensive frameworks, i.e., open-source tools which hand the conduct of an intrusion to a large language model, was a remarkable development which, in the second half of 2026, moved from research prototypes to the routine tooling of cyber-criminals and state-linked actors alike. Aside from the impact on the organisations targeted, this shift generated a body of reporting which is extremely dispersed, with observations being published by security vendors, AI laboratories, national agencies and non-profit scanning projects, each utilising its own vocabulary, fingerprints and counting rules. This paper analyses the rise of agentic offensive frameworks from a cyber-security perspective and highlights the range of events reported globally, from the first academic field observation of an attacking AI agent (October 2024) to the agency alerts of late November 2026. To this end, we propose a novel timeline of 51 reported events, considered within the context of the public release and reporting of the frameworks involved, where each event is categorised by framework and by the type of observation it relies upon (exposure, intrusion, operator-side records, decoy traffic, advisory and risk analysis). The analysis shows how, following what appeared to be a large gap between a framework being named in public and its appearance in governmental alerts (approximately one year), this interval reduced to approximately five weeks. The analysis further reveals that published counts of exposed consoles for a single framework differ by a factor of eight, as sources disagree on fingerprints, time windows and the inclusion of honeypot consoles, and that whilst reports examining operator infrastructure agree that agents operate at machine tempo with little human direction, the few reports which test the results claimed by the agents find many of them to be unfounded. The analysis proceeds to utilise one framework as a case study to demonstrate the path from the first public report to an agency alert. Finally, we reflect on the impact on defenders and on the cyber-security workforce, and outline the measurements which are still lacking. The timeline is released as an open dataset.
\end{abstract}


\section{Introduction}
\IEEEPARstart{T}{he} adoption of large language models (LLMs) by malicious actors, which started with models being used as assistants, quickly became a significant concern for the cyber-security community. For most of 2025, the public discussion of LLMs in cyber-attacks focused on assistance, i.e., models drafting phishing text, explaining an error message or writing a fragment of malware on behalf of a human operator. Vendor reporting through early 2026 described the technology as a force multiplier with a human firmly in control, and in March 2026 one large vendor reported that agentic use was emerging but had not yet been observed at scale~\cite{ev9}.

As the frameworks matured, this led to a secondary and significant threat: a series of indiscriminate, and also a set of targeted, cyber-attacks conducted by agents with little human direction. By the end of November 2026, the national cyber-security agencies of the United States, the United Kingdom and Canada had each published guidance on defending against agentic offensive frameworks~\cite{ev50,ev43,ev42}, and on 13th November 2026 the Federal Bureau of Investigation (FBI) had issued a flash alert dedicated to a single open-source framework~\cite{ev34}.

What is arguably lacking here, and in research, is a broader assessment of the wide range of events reported. The current state of the art is extremely dispersed, with observations being reported by vendors, AI laboratories, governmental agencies and scanning projects. Between early October and early December 2026 alone, we identified 37 separate public reports. These reports use different names for the same tools, different fingerprints to locate them, and different units to count them (e.g., addresses, hosts, deployments, consoles, instances). As a result, the counts published for the same framework over the same two months range from 609 to 4,818. Furthermore, some reports describe victims, some describe attacker servers as seen from the outside, some describe what was discovered inside those servers, and a small number describe traffic observed on decoys. It is therefore extremely challenging for organisations to establish what happened, in which order, and how well each claim is supported, and consequently to develop appropriate protection and response measures.

In this paper we aim to support ongoing research by proposing a novel timeline of reported events involving agentic offensive frameworks, from October 2024 to 5th December 2026, in which each event is categorised by framework and by the type of observation it relies upon. This timeline and the subsequent analysis can assist in understanding how these frameworks are being used and, as a result, in being better prepared to confront them. The timeline forms the key contribution of our work. To complement it, we provide four further contributions: (a) a case study of the path followed by one framework from its first public report to an agency alert; (b) an analysis of where the public reports agree and where they conflict, alongside the reasons for the conflict; (c) a reflection on what remains unmeasured; and (d) an open dataset from which every table and figure presented in this manuscript is generated, providing a foundation which other research can easily build on.

The methodology follows the one we adopted in our earlier timeline of cyber-crime and cyber-attacks during the COVID-19 pandemic~\cite{lallie2021covid}. This paper is structured as follows. Section~\ref{sec:lit} reflects on the relevant literature, including the frameworks, the laboratory studies of what such agents are capable of, and earlier work on attacker opportunism and tempo. We then present our timeline in Section~\ref{sec:timeline}, as well as the methodology used to create it, a dedicated case study and a broader analysis of the reports. In Section~\ref{sec:impact} we discuss the impact on defenders and on the workforce. Section~\ref{sec:data} describes the open data. Section~\ref{sec:conclusion} concludes the paper and outlines directions for future work.

\section{Literature Review}
\label{sec:lit}

\subsection{From Assisted to Agentic}
An agentic offensive framework, as the term is used in agency guidance~\cite{ev50}, wraps an LLM in a loop which plans, runs tools, reads their output and decides upon the next step, with a store of facts shared between the steps. Most of the frameworks named in the 2026 reporting share a planner and worker design, where a planner holds the goal as well as a graph of what has been learned, and dispatches short-lived workers, each pursuing a single intent with shell access. Additionally, several frameworks include a second agent which re-tests each finding, and an approval gate which can require a human decision before a dangerous action is taken.

It should be noted that this design was anticipated by the laboratory literature. PentestGPT demonstrated that a model could direct a penetration test provided that a human typed its commands~\cite{deng2024pentestgpt}. Within a year, agents were shown to exploit one-day vulnerabilities from their descriptions~\cite{fang2024oneday}, and teams of agents coordinated by a planner outperformed single agents on real vulnerabilities~\cite{zhu2024teams}. Incalmo reached critical assets in 37 of 40 multi-host networks, with successful attacks taking between 12 and 54 minutes~\cite{singer2025incalmo}. By 2026, a survey had identified 81 papers on LLM-driven penetration testing~\cite{he2026survey}, and one study compared 13 open-source frameworks side by side~\cite{peng2026frameworks}.

Numerous benchmarks have been proposed alongside these systems, ranging from capture-the-flag suites~\cite{yang2023intercode,shao2024nyuctf,zhang2025cybench} and penetration-testing tasks~\cite{gioacchini2024autopenbench} to real-world web vulnerabilities~\cite{zhu2025cvebench} and multi-step cyber-ranges built by a national institute, on which the best model in late 2026 completed on average 25.2 of the 32 steps of a corporate intrusion~\cite{folkerts2026ranges}. Two findings from this literature are of particular importance when considering the 2026 field reports. Firstly, autonomy comes at a cost: on one benchmark, a fully autonomous agent succeeded on 21\% of the tasks, against 64\% when assisted by a human~\cite{gioacchini2024autopenbench}. Secondly, the scaffold may matter less than the model: general coding agents were shown to perform comparably to purpose-built frameworks~\cite{dhakal2026coding}, which is in line with the field reports of general coding assistants being used for intrusion.

\subsection{Opportunity, Tempo and the Human Baseline}
\label{sec:baseline}
Cyber-crime, as traditional crime, is often described in terms of opportunity, which specifies that for a crime to occur, three factors have to exist: an offender, a suitable target and the absence of a capable guardian (see the Routine Activity Theory reviewed in~\cite{lallie2021covid}). Our earlier timeline demonstrated how opportunistic attackers leveraged a global event, with campaigns following public announcements within days. Agentic frameworks alter a different factor of the same model, i.e., the cost of an attempt. Where the attention of a human operator is the scarce resource, targets have to be selected. Where an agent runs for a few cents per target, however, no such selection is required.

Measurements of human attackers provide the baseline against which the tempo of agents can be judged. In honeypot studies, interactive human sessions are rare: one study flagged 46 of approximately 49,000 command sessions as human based on keystroke timing~\cite{shamsi2022human}, whilst another found 99.23\% of authenticated sessions to be non-interactive~\cite{valeros2026ssh}. Industry reports establish that the average time between initial access and lateral movement for criminal intrusions was 29 minutes in 2025~\cite{crowdstrike2026gtr}, and that the time between entry and reaching the directory server was 3.4 hours~\cite{sophos2026aar}. Furthermore, the time between the public disclosure of a vulnerability and its exploitation had already reduced dramatically before agents were introduced, from 63 days in 2018 to 2019 to 5 days in 2023 according to one vendor~\cite{mandiant2024tte}, with a later estimate indicating that exploitation precedes the patch on average~\cite{mandiant2026tte}.

\subsection{Detecting and Deceiving Agents}
\label{sec:deception}
A parallel body of literature considers whether an attacking agent can be recognised or misled. The first field study deployed a honeypot with embedded prompts and timing checks, and reported 8 possible AI agents amongst 8.1 million attempts~\cite{ev1}. Subsequent work fingerprinted the model and the harness behind an attack based on its behaviour~\cite{ediga2026fingerprint,pasquini2026shibboleth}, utilised prompt injection as a defence~\cite{pasquini2024mantis}, and built decoys which, in a laboratory setting, lured one of the frameworks discussed herein away from real targets~\cite{roh2026gingerbread}. It should be noted, however, that deception works both ways: instructing agents to watch for deception increased their identification of honeypots from 19\% to 97\% in one test-bed~\cite{cordeiro2026deception}.

Whilst these studies enable an understanding of what agents are capable of, none of them measures how the frameworks are used by real attackers. This evidence currently exists only in the grey literature, which is collated in the following section. This paper seeks to address this gap in research and practice.

\section{Timeline of Events Involving Agentic Offensive Frameworks}
\label{sec:timeline}

\subsection{Timeline Creation Methodology}

In this section, we outline the methodology used to create the timeline. We explain the nomenclature, the search terms used to gather the relevant reports, the sources of information we chose to focus on, and the types of observation. We also acknowledge the potential limitations of the work.

\subsubsection{Nomenclature}
Throughout this manuscript, we use the term \emph{event} to refer to a dated public report which states a new observation regarding the malicious use, the exposure or the behaviour of an agentic offensive framework, or of a general coding agent used as one. Two dates are recorded for each event where they differ: the \emph{report date}, i.e., the date the report was initially published, and the \emph{activity window}, i.e., the period during which the reported activity took place. The rationale behind including both dates is that an intrusion may not surface until several weeks after it has been carried out. To guide our analysis, each event is categorised as follows:
\begin{itemize}
\item \emph{Framework:} the tool named in the report (e.g., ARTEX, CyberStrikeAI, Cairn, PentAGI, Strix, HexStrike AI, Villager), ``Coding agent'' for a general coding assistant, or ``Multiple'' where several are named.
\item \emph{Observation type:} abbreviated as X: exposure (consoles counted from the outside), I: intrusion (activity observed at a victim or in the telemetry of a provider), O: operator-side records (files, databases or transcripts recovered from attacker infrastructure), D: decoy (traffic observed on honeypots), A: advisory (agency guidance) and R: risk analysis without observed use. An event may be assigned two types.
\end{itemize}

\subsubsection{Construction of the Timeline}
To aid in the construction of the timeline, we conducted a number of searches to identify reports associated with agentic offensive frameworks. The criteria used to locate the reports are defined below, and are presented in a similar way to our earlier timeline~\cite{lallie2021covid}.

\emph{Keywords used:} The reports were located on 7th December 2026 using general web search, as well as searches restricted to arXiv and to the websites of the main security venues. The queries combined framework names (ARTEX and its Chinese console title, CyberStrikeAI, PentAGI, Cairn, Strix, HexStrike AI, Villager, Xbow) and generic terms (agentic, autonomous, AI-orchestrated, AI agent, LLM agent) with observation terms (in the wild, exposed, campaign, intrusion, honeypot, open directory, advisory). Additionally, the references of each report were followed to identify earlier reports.

\emph{Time range:} We attempted to find the earliest field observation of an attacking AI agent, which is an academic study dated October 2024. To allow for the development of the timeline and the analysis of the findings, 5th December 2026 was defined as the cut-off point.

\emph{Inclusion criteria:} A report is included if it a) states a first-hand observation or an official position, b) names its publisher, and c) carries a date.

\emph{Exclusion criteria:} Although we have created a comprehensive timeline, a number of results were excluded from the research. These included a) press summaries where the primary report was available, b) reports which could not be opened, c) product announcements without observations, and d) laboratory studies, which are reviewed in Section~\ref{sec:lit}. Where the same activity was reported by several organisations, each first-hand report was kept, as the disagreement between them forms part of the analysis.

\emph{Limitations:} Whilst the timeline provides an extensive overview of the threat landscape, it is by no means an exhaustive list of all the events related to agentic offensive frameworks. It should be acknowledged that the sources are vendors with products to sell, laboratories with models to defend, and agencies with a duty to warn, and as such, each may emphasise some facts over others. Furthermore, almost none of the reports describe their methodology in sufficient detail for a count to be reproduced, several reports rely on one another, and the activity dates are often vague (e.g., ``since at least August''). Reports written in Chinese, Japanese and Korean are under-represented as the search was performed in English, although three of the most affected countries are located in East Asia. Finally, the search was performed on a single day by a single author with automated assistance. To this end, every figure quoted in the timeline, as well as every report date, was subsequently verified against the text of the source page, and the dataset records how each event was verified. One report, which could only be traced through press coverage, was removed as a result. Activity windows are provided only where the source states them.

\subsection{The Timeline}
\begin{figure*}[!t]
\centering
\includegraphics[width=\textwidth]{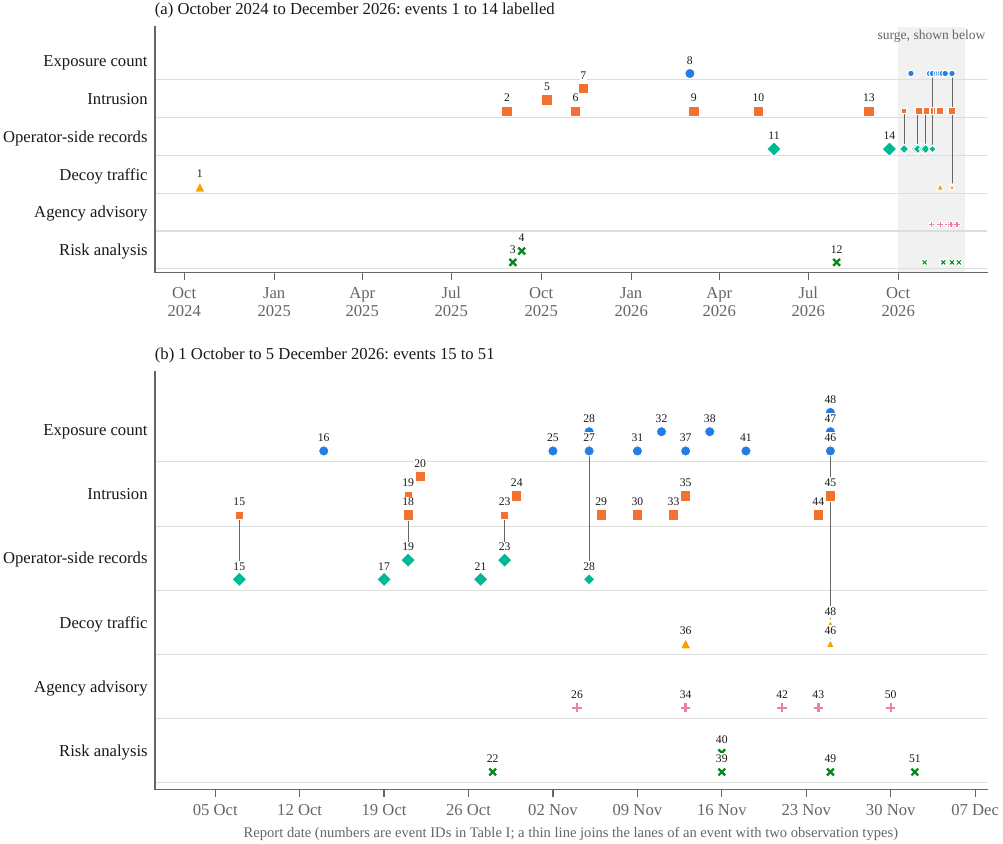}
\caption{Timeline of the 51 reported events by observation type. Panel (a) covers the whole period and labels events 1 to 14; panel (b) enlarges the surge from 1 October 2026 and labels events 15 to 51. An event with two observation types appears in both lanes, joined by a thin line. Markers are stacked where report dates are close.}
\label{fig:timeline}
\end{figure*}

\begin{figure}[!t]
\centering
\includegraphics[width=\columnwidth]{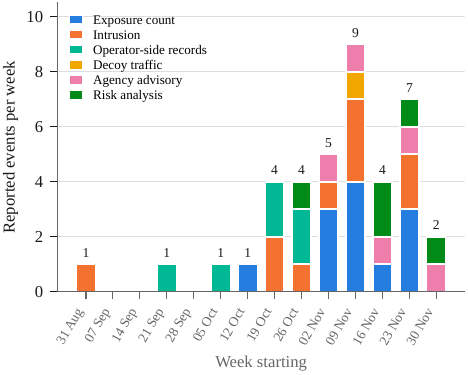}
\caption{Reported events per week from 31 August to 5 December 2026, by primary observation type.}
\label{fig:weekly}
\end{figure}

In this section, we examine the reported events in further detail. Tables~\ref{tab:events-a} and~\ref{tab:events-b} describe the 51 events, ordered by report date to provide a consistent chronological representation. Figure~\ref{fig:timeline} provides a temporal representation of the events, organised in one lane per observation type, whilst Figure~\ref{fig:weekly} provides the number of events reported per week.

\begin{table*}[!t]
\caption{Reported Events Involving Agentic Offensive Frameworks, Events 1 to 26. Type Key: X Exposure, I Intrusion, O Operator-Side Records, D Decoy, A Advisory, R Risk Analysis.}
\label{tab:events-a}
\centering
\footnotesize
\begin{tabularx}{\textwidth}{@{}r L{1.75cm} L{2.9cm} L{1.9cm} l Y L{2.95cm}@{}}
\toprule
ID & Report date & Source & Framework & Type & What was reported & Activity window \\
\midrule
1 & 17 Oct 2024 & Palisade Research (Reworr and Volkov)~\cite{ev1} & Multiple & D & Honeypot with prompt and timing checks: 8 possible AI agents in 8.1 million attempts over about three months & Jul 2024 to Oct 2024 \\
2 & 27 Aug 2025 & Anthropic~\cite{ev2} & Coding agent & I & Data extortion run through a coding agent against at least 17 organisations & n/a \\
3 & 2 Sep 2025 & Check Point~\cite{ev3} & HexStrike AI & R & Forum discussion of using the framework within 12 hours of a Citrix disclosure; no intrusion observed & Aug 2025 \\
4 & 11 Sep 2025 & Straiker~\cite{ev4} & Villager & R & Framework published 23 July 2025, about 10,000 downloads in two months; no intrusion documented & Jul 2025 to Sep 2025 \\
5 & 7 Oct 2025 & OpenAI~\cite{ev5} & Multiple & I & Over 40 networks disrupted since February 2024; actors add AI to existing playbooks & Feb 2024 to Oct 2025 \\
6 & 5 Nov 2025 & Google GTIG~\cite{ev6} & Multiple & I & First malware families that call a model at run time & Jan 2025 to Nov 2025 \\
7 & 13 Nov 2025 & Anthropic~\cite{ev7} & Coding agent & I & State-sponsored espionage campaign: about 30 targets, 80 to 90\% of work done by the agent, 4 to 6 human decision points per campaign & Sep 2025 \\
8 & 2 Mar 2026 & Team Cymru~\cite{ev8} & CyberStrikeAI & X & 21 addresses running the framework, found by banner and flow data & Jan 2026 to Feb 2026 \\
9 & 6 Mar 2026 & Microsoft~\cite{ev9} & Multiple & I & AI as force multiplier; agentic use emerging but not yet observed at scale & n/a \\
10 & 11 May 2026 & Google GTIG~\cite{ev10} & HexStrike AI, Strix & I & Suspected state actor used two frameworks against a technology firm and a security platform; first zero-day judged AI-developed & n/a \\
11 & 27 May 2026 & Mayoral-Vilches~\cite{ev11} & CAI & O & Telemetry of one framework's own users: 230,935 sessions, 36.4\% offensive & Mar 2025 to May 2026 \\
12 & 30 Jul 2026 & Resecurity~\cite{ev12} & Multiple & R & Risk analysis of dual-use offensive agents, naming T3MP3ST, Strix, CyberStrike, XBOW, PentAGI and others; no intrusion observed & n/a \\
13 & Sep 2026 & Anthropic~\cite{ev13} & Coding agent & I & Majority of described operations AI-executed or orchestrated; one actor with a standing fleet of 13 agents & Dec 2025 to Aug 2026 \\
14 & 22 Sep 2026 & Gambit Security~\cite{ev14} & Cairn, Strix, Coding agent & O & One staging server: 1,951 human prompts over 260 sessions, 146 Strix runs, 105 Cairn projects; 27+ companies & Jul 2026 to Sep 2026 \\
15 & 7 Oct 2026 & CrowdStrike~\cite{ev15} & ARTEX & O, I & First public report on ARTEX: open directories with session histories and configuration; South Korean finance & Sep 2026 to Oct 2026 \\
16 & 14 Oct 2026 & AhnLab ASEC~\cite{ev16} & ARTEX & X & 600 addresses, rising to about 900; co-located gateway software and other frameworks & Oct 2026 \\
17 & 19 Oct 2026 & NorForge~\cite{ev17} & Cairn & O & 20+ open panels in three clusters; 1,100+ projects in the largest; about 10\% success; just under 23 hours to goal & n/a \\
18 & 21 Oct 2026 & Microsoft~\cite{ev18} & ARTEX & I & Supply-chain campaign: sign-in attempts at 2,250+ tenants; 151,000+ failed sign-ins peaking at 2,900 a minute; under 3 hours to privileged access & Sep 2026 to Oct 2026 \\
19 & 21 Oct 2026 & CrowdStrike~\cite{ev19} & Coding agent & O, I & Four actors on a coding agent with exposed directories; 15+ healthcare bodies & May 2026 to Aug 2026 \\
20 & 22 Oct 2026 & Wiz~\cite{ev20} & ARTEX & I & 12,000+ forks; sessions of 24 to 30 hours; 60+ sign-on route variants in two minutes & Oct 2026 \\
21 & 27 Oct 2026 & TrendAI~\cite{ev21} & CyberStrikeAI & O & Open directories: a 44-agent setup, at least 19 organisations, 16 in Japan & Oct 2026 \\
22 & 28 Oct 2026 & Cloud Security Alliance~\cite{ev22} & Multiple & R & Synthesis of the Japan and Korea campaigns & n/a \\
23 & 29 Oct 2026 & CrowdStrike~\cite{ev23} & ARTEX & O, I & One controller, 200+ organisations in 14+ countries over 11 days, 9 confirmed post-exploitation; transcripts recovered & Oct 2026 \\
24 & 30 Oct 2026 & Google GTIG and Mandiant~\cite{ev24} & Multiple & I & Bursts of 2 to 25 seconds; about four hours from first account to deep access, 15 minutes in one case; long human pauses between stages & Aug 2026 to Oct 2026 \\
25 & 2 Nov 2026 & RST Cloud~\cite{ev25} & ARTEX, PentAGI, Cairn & X & 1,341 addresses across three frameworks (834 ARTEX); three scanners return 37, 708 and 1,223 for one page title & Nov 2026 \\
26 & 4 Nov 2026 & CERT-In~\cite{ev26} & Multiple & A & Advisory CIAD-2026-0058 (critical): four frameworks used against Indian financial services by one named actor & Nov 2026 \\
 
\bottomrule
\end{tabularx}
\end{table*}

\begin{table*}[!t]
\caption{Reported Events Involving Agentic Offensive Frameworks, Events 27 to 51. Type Key as in Table~\ref{tab:events-a}}
\label{tab:events-b}
\centering
\footnotesize
\begin{tabularx}{\textwidth}{@{}r L{1.75cm} L{2.9cm} L{1.9cm} l Y L{2.95cm}@{}}
\toprule
ID & Report date & Source & Framework & Type & What was reported & Activity window \\
\midrule
27 & 5 Nov 2026 & Censys~\cite{ev27} & ARTEX & X & 1,465 hosts, about 650 in two templated blocks, so about 815 deployments; 32 open directories & Nov 2026 \\
28 & 5 Nov 2026 & Check Point Research~\cite{ev28} & ARTEX & X, O & 2,557 systems ever, 1,608 live; 10 exposed databases read; three campaigns; one with 230 findings and no money gained & Oct 2026 \\
29 & 6 Nov 2026 & Microsoft~\cite{ev29} & ARTEX & I & Criminal group against Southeast Asian finance & Oct 2026 to Nov 2026 \\
30 & 9 Nov 2026 & Datadog~\cite{ev30} & ARTEX & I & Victim-side cloud telemetry; hundreds of consoles & Nov 2026 \\
31 & 9 Nov 2026 & GitGuardian~\cite{ev31} & Multiple & X & About 45 frameworks catalogued; 1,428 services for one family & Nov 2026 \\
32 & 11 Nov 2026 & Unit 42~\cite{ev32} & Multiple & X & 1,323 CyberStrikeAI hosts, 609 ARTEX hosts, 21 running both; 14 tools reviewed & Oct 2026 \\
33 & 12 Nov 2026 & Unit 42~\cite{ev33} & Cairn & I & 25 operations, 19+ organisations, 10 breached; 20 minutes to 50+ hours each & Aug 2026 to Sep 2026 \\
34 & 13 Nov 2026 & FBI~\cite{ev34} & ARTEX & A & Flash alert: use since at least August 2026; over 1,600 exposed consoles; under three hours to privileged access & Aug 2026 to Nov 2026 \\
35 & 13 Nov 2026 & Cloudflare~\cite{ev35} & Multiple & I & 30 times growth in daily orchestrator requests since 1 October; 50+ framework families & Oct 2026 to Nov 2026 \\
36 & 13 Nov 2026 & Amazon Threat Intelligence~\cite{ev36} & ARTEX & D & Decoys posing as model services captured requests from ARTEX agents that carried the agents' own campaign records, 3 October to 5 November & Oct 2026 to Nov 2026 \\
37 & 13 Nov 2026 & Ostorlab~\cite{ev37} & ARTEX & X & Comparison of four published counts (800+, 2,557, 1,645 and about 1,300); backdoored container image & Nov 2026 \\
38 & 15 Nov 2026 & ExtraHop~\cite{ev38} & ARTEX & X & 3,447 exposed directories acting as hosts; 9.5\% with another framework's files & Nov 2026 \\
39 & 16 Nov 2026 & Cloud Security Alliance~\cite{ev39} & ARTEX & R & Index of primary sources on the framework and its forks & n/a \\
40 & 16 Nov 2026 & ThreatDefence~\cite{ev40} & ARTEX & R & Detection and hunting guidance; cites fork families & n/a \\
41 & 18 Nov 2026 & Spectrum~\cite{ev41} & Multiple & X & 2,335 consoles on 2,022 addresses & Nov 2026 \\
42 & 21 Nov 2026 & Canadian Centre for Cyber Security~\cite{ev42} & Multiple & A & Shares of observed infrastructure: about 46\%, 28\% and 14\% for the three largest frameworks & Nov 2026 \\
43 & 24 Nov 2026 & UK NCSC~\cite{ev43} & Multiple & A & Marked rise since September 2026; six frameworks named & Sep 2026 to Nov 2026 \\
44 & 24 Nov 2026 & Unit 42~\cite{ev44} & Multiple & I & 10+ campaigns; median gap between commands 23.9 s for humans, 1.4 s for agents & Jul 2026 to Sep 2026 \\
45 & 25 Nov 2026 & Microsoft~\cite{ev45} & ARTEX & I & Secret search to key vault exfiltration in five minutes & Nov 2026 \\
46 & 25 Nov 2026 & Shadowserver~\cite{ev46} & Multiple & X, D & Daily scans of 15 frameworks, about 4,200 instances; decoys: 80+ framework hosts, 10,000+ events in two weeks, nearly half active under an hour & Nov 2026 \\
47 & 25 Nov 2026 & ONYPHE~\cite{ev47} & Multiple & X & 9,169 addresses over 30 days across 22 frameworks; 1,430 judged honeypots & Oct 2026 to Nov 2026 \\
48 & 25 Nov 2026 & SecurityScorecard~\cite{ev48} & Multiple & X, D & 7,127 framework servers; decoys logged 47,548 requests from 1,928 addresses and no visitor calling a tool on the decoy tool servers & Oct 2026 to Nov 2026 \\
49 & 25 Nov 2026 & Cloud Security Alliance~\cite{ev49} & Multiple & R & Position paper naming the class agentic offensive frameworks & n/a \\
50 & 30 Nov 2026 & CISA with Canadian Cyber Centre~\cite{ev50} & Multiple & A & Alert on defending against agentic offensive frameworks; incidents at federal, state and critical infrastructure bodies & Aug 2026 to Nov 2026 \\
51 & 2 Dec 2026 & Cloud Security Alliance~\cite{ev51} & ARTEX & R & Counter-exploitation and deception as defence & n/a \\
 
\bottomrule
\end{tabularx}
\end{table*}

The timeline reveals three distinct periods, which are discussed below.

\emph{Precursors (October 2024 to early 2026):} This period comprises events 1 to 9. The observations relate to general coding agents and to models misused through commercial services, as reported by the laboratories operating them. Dedicated frameworks only appear as risk analyses (e.g., a forum discussion, a download count). The single exposure count of this period identified 21 addresses~\cite{ev8}.

\emph{Emergence (May to September 2026):} This period comprises events 10 to 14. A state actor is reported to be utilising two open-source frameworks~\cite{ev10}, and the first operator-side records appear~\cite{ev11,ev14}. It is notable that activity later attributed to this period (events 19, 33 and 44) was already under way but had not yet been reported.

\emph{Surge (October to December 2026):} This period comprises events 15 to 51, i.e., 37 events (73\% of the timeline) in eight weeks. From this point onwards, it is clear that the timeframe between reports reduces dramatically, to the point that in some weeks several unique events were being reported. The first public report on the dominant framework is dated 7th October 2026~\cite{ev15}. Within six weeks the FBI had issued a flash alert~\cite{ev34}, and within eight weeks CISA had published its own alert~\cite{ev50}.

\subsection{Case Study: One Framework From First Report to Agency Alert}
\begin{figure}[!t]
\centering
\includegraphics[width=\columnwidth]{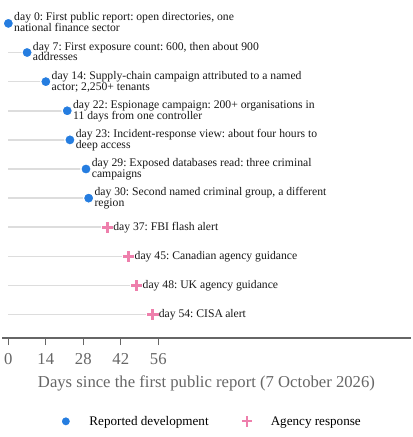}
\caption{The case-study framework from first public report to agency alerts, in days since 7 October 2026.}
\label{fig:case}
\end{figure}

The speed at which one framework moved from obscurity to agency alerts was quite exceptional, and in this section we use this framework as a case study. The framework was first reported publicly on 7th October 2026 (\ev{15}), although the FBI later dated its malicious use to at least August (\ev{34}). Table~\ref{tab:case} and Figure~\ref{fig:case} associate each reported development with the response which followed.

\begin{table}[!t]
\caption{Reported Developments and Responses for the Case-Study Framework, 2026}
\label{tab:case}
\centering
\footnotesize
\begin{tabularx}{\columnwidth}{@{}l Y r@{}}
\toprule
Date & Development & Days \\
\midrule
7 Oct & First public report: open directories, one national finance sector~\cite{ev15} & 0 \\
14 Oct & First exposure count: 600, then about 900 addresses~\cite{ev16} & 7 \\
21 Oct & Supply-chain campaign attributed to a named actor; 2,250+ tenants~\cite{ev18} & 14 \\
29 Oct & Espionage campaign: 200+ organisations in 11 days from one controller~\cite{ev23} & 22 \\
30 Oct & Incident-response view: about four hours to deep access~\cite{ev24} & 23 \\
5 Nov & Exposed databases read: three criminal campaigns~\cite{ev28} & 29 \\
6 Nov & Second named criminal group, a different region~\cite{ev29} & 30 \\
13 Nov & FBI flash alert~\cite{ev34} & 37 \\
21 Nov & Canadian agency guidance~\cite{ev42} & 45 \\
24 Nov & UK agency guidance~\cite{ev43} & 48 \\
30 Nov & CISA alert~\cite{ev50} & 54 \\
 
\bottomrule
\end{tabularx}
\end{table}

\begin{figure}[!t]
\centering
\includegraphics[width=\columnwidth]{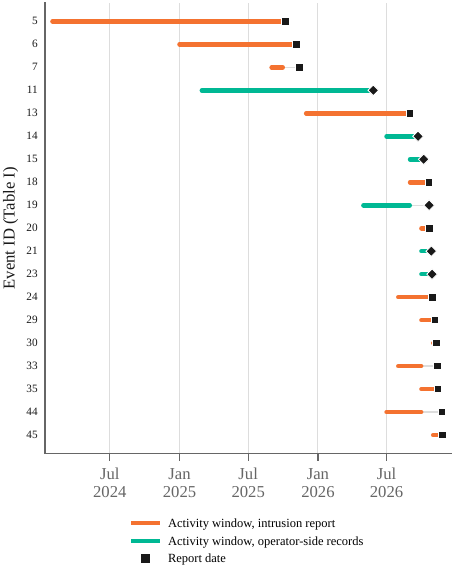}
\caption{Activity window and report date for the intrusion and operator-side events from August 2025 that state when the activity took place. Windows are stored to the month.}
\label{fig:lag}
\end{figure}

Three observations can be drawn from this case study. Firstly, the response was fast by historical standards, with 37 days separating the first public report from a federal alert. Secondly, the spread across types of malicious actors was faster still: within 30 days, the same open-source tool was reported in the hands of a state-linked espionage group, a supply-chain actor and two criminal groups operating in different regions. Thirdly, the reporting lagged the activity by weeks to months, as several reports published in October and November describe intrusions which took place in August and September (see Figure~\ref{fig:lag}).

This pattern is similar to the one we observed for pandemic-themed cyber-attacks, where campaigns followed announcements within days~\cite{lallie2021covid}, albeit with one notable difference. During the pandemic, cyber-criminals reacted to public events. In the present case, the public reports are themselves events to which attackers may react. Several sources document forks and renamed variants of the framework~\cite{ev31,ev37,ev40}. However, whether these variants follow the publication of fingerprints is not established by any of the reports, and we should emphasise that more work needs to be done in this regard.

\subsection{Analysis of the Reports}

\subsubsection{Exposure Counts}
\begin{figure}[!t]
\centering
\includegraphics[width=\columnwidth]{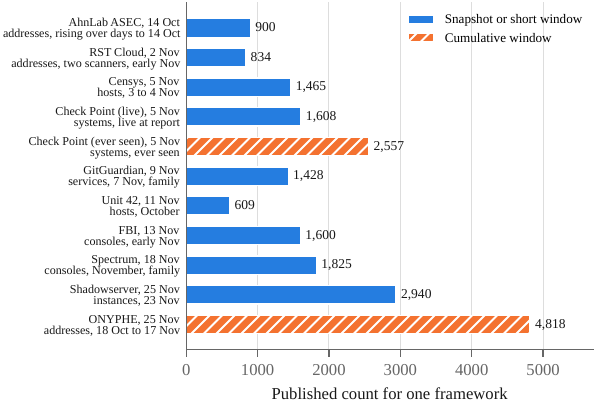}
\caption{Published counts for the case-study framework in order of report date, with the unit and window each source used. Hatched bars are cumulative counts over a long window; the others are snapshots.}
\label{fig:counts}
\end{figure}

Table~\ref{tab:counts} and Figure~\ref{fig:counts} provide a summary of the exposure counts published for the case-study framework.

\begin{table}[!t]
\caption{Published Exposure Counts for One Framework, October to November 2026}
\label{tab:counts}
\centering
\footnotesize
\begin{tabularx}{\columnwidth}{@{}l L{2.2cm} r Y@{}}
\toprule
Report & Source & Count & Unit and window \\
\midrule
14 Oct & AhnLab ASEC~\cite{ev16} & 900 & addresses, rising over days to 14 Oct \\
2 Nov & RST Cloud~\cite{ev25} & 834 & addresses, two scanners, early Nov \\
5 Nov & Censys~\cite{ev27} & 1,465 & hosts, 3 to 4 Nov \\
5 Nov & Check Point (live)~\cite{ev28} & 1,608 & systems, live at report \\
5 Nov & Check Point (ever seen)~\cite{ev28} & 2,557 & systems, ever seen \\
9 Nov & GitGuardian~\cite{ev31} & 1,428 & services, 7 Nov, family \\
11 Nov & Unit 42~\cite{ev32} & 609 & hosts, October \\
13 Nov & FBI~\cite{ev34} & 1,600 & consoles, early Nov \\
18 Nov & Spectrum~\cite{ev41} & 1,825 & consoles, November, family \\
25 Nov & Shadowserver~\cite{ev46} & 2,940 & instances, 23 Nov \\
25 Nov & ONYPHE~\cite{ev47} & 4,818 & addresses, 18 Oct to 17 Nov \\
 
\bottomrule
\end{tabularx}
\end{table}

As shown, the published counts range from 609 to 4,818, and there may be a number of reasons for this. We identified five. \emph{Window:} a 30-day cumulative count cannot be compared with a one-day snapshot when consoles are short-lived. \emph{Unit:} a single machine with numerous adjacent addresses can be counted as one deployment or as hundreds of hosts; the only source which collapsed templated blocks reduced its count by 44\%~\cite{ev27}. \emph{Fingerprint:} one report shows three scanners returning 37, 708 and 1,223 results for the same page title~\cite{ev25}. \emph{Family:} forks are counted with the parent framework by some sources and separately by others. \emph{Honeypots:} one source judged 1,430 of the addresses it counted across all frameworks to be honeypots deployed by researchers~\cite{ev47}. It should be noted that none of the reports provides the lifetime of a console, and consequently the cumulative and snapshot counts cannot be reconciled using the published data.

\subsubsection{Intrusion Tempo}
The victim-side reports agree on speed. Privileged access is reported in under three hours~\cite{ev18,ev34}, deep access in approximately four hours, and in 15 minutes in one case~\cite{ev24}, whilst the time delay between a search for secrets and their exfiltration was 5 minutes~\cite{ev45}. The only direct comparison available reports a median gap between commands of 23.9 seconds for human operators and of 1.4 seconds for agents~\cite{ev44}, although the sample size is not stated. It is useful to consider these figures in the context of the human baseline described in Section~\ref{sec:baseline}, i.e., a criminal breakout time of 29 minutes and 3.4 hours to reach the directory server. This examination reveals that the agent figures for complete intrusions are similar or somewhat faster, whereas the per-command tempo is an order of magnitude faster. The reports therefore indicate that agents compress the keyboard work but not necessarily the campaign, as one report notes long human pauses between the stages~\cite{ev24}.

It is in terms of scale that the reports depart from the human baseline, with 200 organisations targeted in 11 days from a single controller~\cite{ev23}, 151,000 failed sign-ins peaking at 2,900 per minute~\cite{ev18}, and 1,100 projects in one cluster of panels~\cite{ev17}.

\subsubsection{Autonomy}
Estimates of human involvement are only available from operator-side records and from the view one laboratory has of its own service. These estimates range from 4 to 6 human decision points per campaign~\cite{ev7}, to 27 operator prompts in a two-week campaign, most of them enquiring about progress~\cite{ev28}, and to 1,951 human prompts over 260 sessions on a server where a general coding agent was used interactively~\cite{ev14}. This indicates that dedicated frameworks run with little direction once the goals have been set, whilst general coding agents are driven turn by turn. However, none of the reports states a rate of intervention per unit of agent work.

\subsubsection{Outcomes}
Only a small number of reports test whether the agents achieved what they recorded, and those which do are sobering from the perspective of the attacker. In one criminal campaign, the framework logged 230 findings across 292 objectives whilst the wallet of the operator received nothing; the verdicts of success relied on responses which merely contained the word~\cite{ev28}. One source estimates a success in approximately one in ten projects~\cite{ev17}. Moreover, one decoy operator reports that no visitor called a tool on its decoy tool servers~\cite{ev48}. Nevertheless, these reported cyber-attacks still pose a tangible threat, as demonstrated by the confirmed breaches: 9 organisations with post-exploitation activity in one campaign~\cite{ev23}, 10 of 19 organisations breached in another~\cite{ev33}, and the data of approximately 67,000 individuals in a third~\cite{ev34}. To reflect more generally on the outcomes, we can see that agents fail often and at a low cost, and succeed often enough to matter.

\subsubsection{Actors and Targets}
In terms of malicious actors, the reports name state-linked espionage~\cite{ev7,ev10,ev23,ev33}, supply-chain intrusion~\cite{ev18} and financially motivated cyber-crime~\cite{ev2,ev14,ev28,ev29}. In terms of sectors, finance is the most recurrent (South Korea, Southeast Asia, India), followed by technology and software vendors, healthcare, online retail, semiconductors and defence. In terms of the location of the victims, East and Southeast Asia account for the majority of the named cases, which may however reflect who reports as much as who is attacked. Finally, in terms of models, the operator-side reports name low-cost models reached through gateways far more often than the commercial services whose providers publish misuse reports, and one report notes safety refusals on a single commercial model only~\cite{ev28}.

\section{Impact on Defenders and the Workforce}
\label{sec:impact}
In our earlier timeline, we reflected on how a sudden change in working patterns left organisations and citizens exposed. In this section, we discuss the corresponding question, i.e., how a sudden change in the cost borne by the attacker affects defenders and the wider cyber-security workforce.

\emph{Known weaknesses:} The agency guidance is consistent in stating that the frameworks exploit known weaknesses, such as exposed management interfaces, reused credentials and unpatched edge devices~\cite{ev43,ev50}. What has changed is that every exposed weakness is now discovered, as discovery comes at almost no cost. Consequently, prioritising remediation by the likelihood of an attack loses its meaning when the attacker no longer prioritises.

\emph{Alert volume:} A campaign generating 151,000 failed sign-ins in a single burst~\cite{ev18} reaches a monitoring team sized for human adversaries. The reports therefore imply that the load is shifting from investigation to triage, at the very moment where attackers have automated their own triage poorly.

\emph{Detection opportunities:} Machine tempo is, in itself, a signal. Examples include gaps of under two seconds between varied commands, dozens of route variants within minutes, and rotating callback addresses~\cite{ev20,ev24,ev44}. Furthermore, several reports publish fingerprints for the consoles and for the traffic generated by the agents~\cite{ev31,ev40,ev46}. The laboratory work discussed in Section~\ref{sec:deception} suggests that deception is effective against current agents, although it should be noted that agents can be instructed to resist it.

\emph{Exposure of the attackers:} A remarkable number of reports rely on files which the operators left exposed, e.g., session histories, configuration files and databases (events 14, 15, 17, 19, 21, 23, 27 and 28 in Tables~\ref{tab:events-a} and~\ref{tab:events-b}). Operators who delegate the intrusion appear to dedicate little attention to their own infrastructure. For defenders and investigators, this represents a source of evidence which is unprecedented in volume. For researchers, however, it raises the ethical questions associated with data of illicit origin.

\emph{Skills:} If the keyboard work of an intrusion is automated, the scarce skills on both sides move towards goal setting, the validation of results and the handling of exceptions. Reports of operators asking an agent for its status, and of agents claiming successes which did not occur, describe an attacker workforce facing the same challenge of supervising automation that defenders will face.

\section{Open Data}
\label{sec:data}
To support ongoing research, the timeline is released as an open dataset, enabling it to be verified, corrected and extended. The dataset comprises four comma-separated files: a) the 51 events (identifier, report date and its precision, source, framework, observation types, a one-sentence summary, activity window, address of the report, and how the row was verified); b) the 11 published exposure counts presented in Table~\ref{tab:counts}, alongside their unit, their window and whether the count is a snapshot or cumulative; c) the case-study rows presented in Table~\ref{tab:case}; and d) the code list for the observation types. A build script holds the records and generates the files, the content of Tables~\ref{tab:events-a} to~\ref{tab:counts} and the event references, whilst a second script generates Figures~\ref{fig:timeline} to~\ref{fig:counts} from the files alone. Adding a report therefore only requires one line and one rebuild.

It should be noted that the dataset contains public reports only. It does not include measurements of our own, addresses, credentials, attacker files, or victim details beyond what each cited report itself publishes. The \texttt{verified} column states, for every row, how its figures were checked. At the time of writing, all 51 rows have had their figures and report dates verified against the text of the source page. The files and scripts will be deposited in a public archive with a persistent identifier upon acceptance (address to be added).

\section{Conclusion and Future Work}
\label{sec:conclusion}
The emergence of agentic offensive frameworks has generated remarkable circumstances for the cyber-security community: in twenty-six months, the public record moved from 8 possible AI agents amongst 8 million honeypot connections to agency alerts naming an entire class of tools. Our analysis of the reported events has revealed three distinct periods, a surge of 37 events in eight weeks, and a path of 37 days from the first public report to a federal alert for the dominant framework. The analysis has also shown that the reports agree on tempo and scale, and that they conflict on counts for reasons which can be identified, namely the window, the unit, the fingerprint, the family and the inclusion of honeypots.

Whilst this analysis is useful, it also reveals what the public record does not contain. None of the sources reports how long a console lives, and as a result the counts cannot be reconciled. None of the sources reports a rate of human intervention, and the term ``autonomous'' therefore remains an adjective. None of the sources tests the results of the agents systematically, and the balance between failure and success therefore remains anecdotal. Finally, there is, at the time of writing, no peer-reviewed study measuring the deployed frameworks. Each of these gaps can be addressed through measurement, and we are pursuing them in separate work.

Three further directions for future work have been identified. Firstly, the dataset should be maintained, enabling later reports to be added and counts to be compared using stated units. Secondly, the search should be repeated in Chinese, Japanese and Korean, as a significant share of the first-hand reporting on the earliest campaigns was published in these languages. Thirdly, the relationship between published fingerprints and the adaptation of the attackers deserves further study: if consoles change following a report, the reporting itself shapes what later counts are able to observe. None of the sources we examined tests this.

For defenders, the practical conclusion is the one reached by the agencies, i.e., the weaknesses are familiar and the time available to remediate them is shorter. For researchers, it is that a field evolving this quickly has, so far, been documented almost entirely outside of the peer-reviewed literature, and that the first task is to turn dispersed reports into evidence which can be verified.

\bibliographystyle{IEEEtran}
\bibliography{references,generated/events}

\end{document}